\documentclass[aps,prb,reprint,amsmath,amssymb,longbibliography,floatfix]{revtex4-2}
\usepackage[T1]{fontenc}
\usepackage{lmodern}
\usepackage{mathtools,bm,booktabs,microtype}
\usepackage{graphicx}
\usepackage{tikz}
\usepackage{pgfplots}
\pgfplotsset{compat=1.16}
\usetikzlibrary{arrows.meta,decorations.markings}
\usepackage[hidelinks]{hyperref}
\hypersetup{pdftitle={Rigorous lower bound on the Mott gap in  the Hubbard model on arbitrary graphs},pdfauthor={}}
\newcommand{\Tr}{\operatorname{Tr}}
\newcommand{\dd}{\mathrm d}

\newcommand{\norm}[1]{\left\lVert#1\right\rVert}
\newcommand{\ket}[1]{\lvert#1\rangle}

\begin{document}
\title{Rigorous lower bound on the Mott gap in  the Hubbard model on arbitrary graphs}
\author{Tarun Grover}

\affiliation{
	Department of Physics,
	University of California at San Diego,
	La Jolla, California 92093, USA
}

\begin{abstract}

We establish Mott insulating behavior in the half-filled single-band Hubbard model on any graph at sufficiently strong repulsion by deriving an explicit lower bound on the charge gap, a result that had remained elusive even on standard lattices in $d>1$. Remarkably, one can bound fluctuations of the total charge by a sum over closed space-time trajectories of a \textit{single} particle. The charge gap then results from the suppression of tunneling events around the thermal circle via a Peierls-type energy--entropy  argument. Our main result is that \textit{on any graph}, at chemical potential $\mu = U/2$, adding or removing $q$ electrons costs at least $q \Delta$, where $\Delta = \sqrt{(U/2-W)^2-2W^2}$, provided $U > 2(1+\sqrt{2})W$. Here $U$ is the onsite repulsion and $W$ is the operator norm of the matrix of hopping magnitudes, which equals $z |t|$ for a lattice with coordination number $z$ and uniform hopping $t$. At $T=0$ the model therefore remains at half filling and is incompressible whenever $|\mu-U/2|<\Delta$. The bound is uniform in volume and requires no assumption about the many-body spectral gap, so it applies even if charge-neutral excitations are gapless.  On a torus with finite-range hopping, we likewise bound paths that wind around a spatial cycle and show that threading $\pi$ flux through it changes the ground-state energy by an amount exponentially small in its circumference. We obtain analogous results for the attractive Hubbard model with the roles of charge and spin exchanged.

\end{abstract}
\maketitle

Mott insulators are ubiquitous in nature and play a prominent role in a wide variety of phenomena such as antiferromagnetism, unconventional superconductivity, non-Fermi liquids, fractionalized phases of matter and metal-insulator transitions~\cite{deBoerVerwey1937,MottPeierls1937,fazekas1999lecture,Anderson87, Lee06_rev,SavaryBalents17,PowellMcKenzie2011,KanodaKato2011,Imada_rev,Hubbard64,BrinkmanRice1970,Georges96,Senthil2008ContinuousMott,KhomskiiStreltsov2021,Khaliullin2005,Basov2011}. Given how well established Mott insulating behavior is experimentally, it is surprising that, to the best of our knowledge, proving a charge gap in the paradigmatic single-band Hubbard model~\cite{Hubbard63,Gutzwiller1963,Kanamori1963,Arovas2022} at half filling in $d > 1$ remains an open problem even at strong repulsion~\cite{ValentiEtAl1991,Tian1998,KoteckyUeltschi1999}. To appreciate this challenge, consider a single-band repulsive Hubbard model at half-filling on a triangular lattice with hopping matrix element $t$ and onsite Coulomb repulsion $U$. At infinite $U$, the ground state is macroscopically degenerate, and at large $U/t$, one can systematically derive an effective spin-only Hamiltonian via degenerate perturbation theory in $t/U$.  To establish a charge gap, however, we must compare the half-filled ground-state energy of the full Hubbard model with the ground-state energies in the sectors with one more or one fewer electron. The difficulty is that hopping lowers both energies by an extensive amount, so even a small error per site
in estimating either energy can overwhelm the charge gap we are trying to establish~\cite{BravyiDiVincenzoLoss2011}. As a contrast, consider the spinless Bose-Hubbard model at integer filling. At $t=0$, it has a unique gapped ground state and the gap survives for sufficiently small $t/U$ by standard perturbative stability results~\cite{Yarotsky2006,DelVecchioFrohlichPizzo2023}.

In this work, we resolve this question. We prove an explicit, volume-independent lower bound
on the charge gap of the half-filled repulsive Hubbard model on
\textit{any graph} at sufficiently large $U$.  At zero field, we also show that for finite-range hopping on a torus, twisting the boundary conditions changes the ground-state energy by an amount exponentially small in the system’s linear size.
Finally, we derive analogous results on the spin gap of the attractive-$U$ Hubbard model.

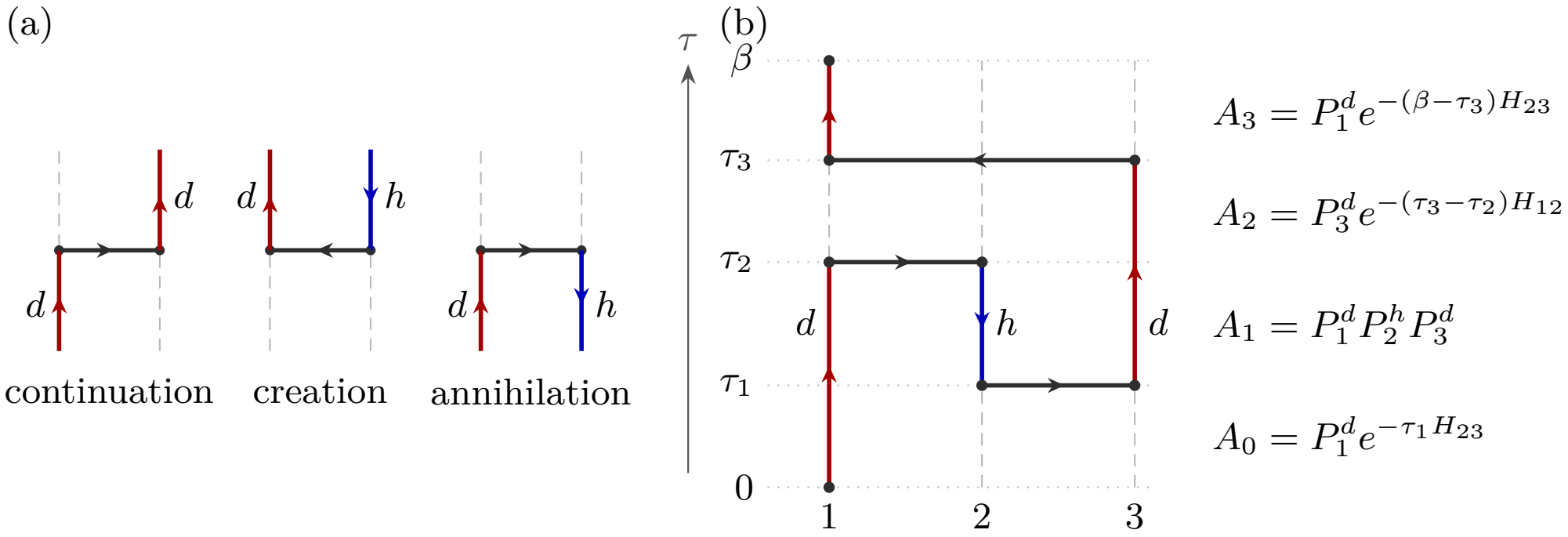
\begin{figure*}[t]
\centering
\begin{tikzpicture}[x=1cm,y=1cm,font=\small,>=Stealth,
  track/.style={gray!55,densely dashed,thin},
  directed/.style={line width=1.05pt,postaction={decorate},
    decoration={markings,mark=at position .54 with {\arrow{Stealth[length=4pt,width=3.6pt]}}}},
  doublon/.style={directed,red!64!black},
  holon/.style={directed,blue!72!black},
  hop/.style={directed,black!82},
  vertex/.style={fill=black!82}]

\begin{scope}[yshift=.05cm]
\node[anchor=west] at (-.57,3.85) {(a)};
\foreach \x/\kind in {0/continuation,1.78/creation,3.56/annihilation}{
  \draw[track] (\x,1.1)--(\x,2.8);
  \draw[track] (\x+.85,1.1)--(\x+.85,2.8);
  \node at (\x+.425,.76) {\kind};
  \fill[vertex] (\x,1.95) circle (1.2pt);
  \fill[vertex] (\x+.85,1.95) circle (1.2pt);
}
\draw[doublon] (0,1.1)--(0,1.95);
\draw[hop] (0,1.95)--(.85,1.95);
\draw[doublon] (.85,1.95)--(.85,2.8);
\node[left] at (0,1.5) {$d$};
\node[right] at (.85,2.42) {$d$};

\draw[holon] (2.63,2.8)--(2.63,1.95);
\draw[hop] (2.63,1.95)--(1.78,1.95);
\draw[doublon] (1.78,1.95)--(1.78,2.8);
\node[left] at (1.78,2.42) {$d$};
\node[right] at (2.63,2.42) {$h$};

\draw[doublon] (3.56,1.1)--(3.56,1.95);
\draw[hop] (3.56,1.95)--(4.41,1.95);
\draw[holon] (4.41,1.95)--(4.41,1.1);
\node[left] at (3.56,1.5) {$d$};
\node[right] at (4.41,1.5) {$h$};
\end{scope}

\begin{scope}[xshift=6.5cm]
\node[anchor=west] at (-1.05,3.90) {(b)};
\foreach \x/\site in {0/1,1.29/2,2.58/3}{
  \draw[track] (\x,0)--(\x,3.60);
  \node[below] at (\x,-.03) {$\site$};
}
\foreach \y/\time in {0/0,.86/\tau_1,1.90/\tau_2,2.76/\tau_3,3.60/\beta}{
  \draw[gray!55,dotted] (-.52,\y)--(2.75,\y);
  \node[left] at (-.52,\y) {$\time$};
}
\draw[->,black!68] (-1.19,.12)--(-1.19,3.57) node[above] {$\tau$};

\draw[doublon] (0,0)--(0,1.90);
\draw[hop] (0,1.90)--(1.29,1.90);
\draw[holon] (1.29,1.90)--(1.29,.86);
\draw[hop] (1.29,.86)--(2.58,.86);
\draw[doublon] (2.58,.86)--(2.58,2.76);
\draw[hop] (2.58,2.76)--(0,2.76);
\draw[doublon] (0,2.76)--(0,3.60);
\foreach \x/\y in {0/0,0/1.90,1.29/1.90,1.29/.86,2.58/.86,2.58/2.76,0/2.76,0/3.60}
  \fill[vertex] (\x,\y) circle (1.35pt);
\node[left] at (0,1.40) {$d$};
\node[right] at (1.29,1.40) {$h$};
\node[right] at (2.58,1.40) {$d$};

\node[anchor=west] at (3.12,.43) {$A_0=P_1^d e^{-\tau_1 H_{23}}$};
\node[anchor=west] at (3.12,1.38) {$A_1=P_1^d P_2^h P_3^d$};
\node[anchor=west] at (3.12,2.33) {$A_2=P_3^d e^{-(\tau_3-\tau_2) H_{12}}$};
\node[anchor=west] at (3.12,3.18) {$A_3=P_1^d e^{-(\beta-\tau_3) H_{23}}$};
\end{scope}
\end{tikzpicture}
\caption{(a) Space-time diagrams depicting the propagation of a doublon or holon, or the creation/annihilation of a doublon--holon pair.
Arrows follow doublons ($d$) forward in imaginary time and holons ($h$) backward.
(b) A closed curve on a three-site system, with imaginary times $0$ and $\beta$ identified.
The curve switches from $d$ to $h$ at $\tau_2$ and back to $d$ at $\tau_1$, so $\#(d\leftrightarrow h)=2$. A time slice between these hops crosses two doublons and one holon, and therefore the winding $w_\gamma=2-1=1$. The operators $A_i$ defining the weight of this curve (see Eq.~\eqref{eq:curve-trace}) are shown on the right for each time interval and can be read off directly from the curve: the projectors fix the doublon/holon occupations along the curve, while the remaining sites evolve with their full Hubbard Hamiltonian.}
\label{fig:curves}
\end{figure*}

We begin by summarizing our main results. First consider the repulsive Hubbard Hamiltonian on a finite graph \(\Lambda\) of \(V\) sites in a uniform Zeeman field $B$,
\begin{align}
&H(\mu,B)=-\sum_{\langle ij\rangle,\sigma}
(t_{ij} c^\dagger_{i\sigma}c_{j\sigma}+ t^{*}_{ij} c^\dagger_{j\sigma}c_{i\sigma})
\nonumber\\
&\qquad+\frac U2\sum_i(n_{i\uparrow}+n_{i\downarrow}-1)^2-(\mu-U/2)Q-BM.
\label{eq:repulsive}
\end{align}
Here $Q=N_\uparrow+N_\downarrow-V$ is the charge relative to half filling and $M=N_\uparrow-N_\downarrow$ is the total magnetization, with $N_\sigma=\sum_i n_{i\sigma}$. Equivalently, $Q$ is the number of doubly occupied sites (doublons) minus the number of empty sites (holons). The hopping $t_{ij}$ can be complex, and the sum over $\langle ij\rangle$ runs over the distinct edges of $\Lambda$.

At fixed $B$ and $\mu=U/2$, let $E_0(N)$ be the lowest energy of $H(U/2,B)$ in the sector with $N$ electrons. For $U/2+|B|>(1+\sqrt{2})W$, we prove
\begin{equation}
\begin{gathered}
E_0(V+q)-E_0(V) \geq \Delta |q|,\\
\Delta=\sqrt{(U/2+|B|-W)^2-2W^2},
\end{gathered}
\label{eq:charge-bound}
\end{equation}
for every allowed integer $q$, where $W$ is the operator norm of the matrix with entries $|t_{ij}|$ ($W=z|t|$ for coordination number $z$ and uniform hopping magnitude $|t|$). Since $\Delta>0$, every sector
with $N\ne V$ has higher energy than the half-filled sector.
Changing the chemical potential from $U/2$ to $\mu$ shifts this energy
difference by $-(\mu-U/2)q$, so every ground state remains half filled
throughout $|\mu-U/2|<\Delta$. The zero-temperature compressibility
therefore vanishes throughout this interval. The above result also implies a gap for adding or removing a pair of electrons and therefore also rules out superconducting long-range order throughout this
interval for local models~\cite{TasakiWatanabe}.

We also show that in the same range of $U/W$ for which we establish the charge gap at zero field, and assuming finite-range hopping on a torus, twisting the boundary conditions along the $x$ direction by any angle $\phi \in (0,2\pi)$ changes the ground-state energy by an amount exponentially small in $L_x$, the linear size along $x$. Specifically, $|E(\phi)-E(0)| \leq C|\phi| A_\perp e^{-cL_x}$, where $A_\perp$ is the transverse cross-sectional area and $c$ scales as $\log(U/W)$ and $C$ is a constant.

For the attractive Hubbard model, the argument and the results have the same form, but with the roles of spin and charge, as well as those of the chemical potential and magnetic field, exchanged. For an onsite attraction $-U$ with $U > 0$, we find that exactly the same condition $U/2>(1+\sqrt{2})W$ guarantees a spin gap at every chemical potential
and for every Zeeman field satisfying $|B|<\Delta$, where $\Delta$ is given by Eq.~\eqref{eq:charge-bound} evaluated at $B=0$. Throughout this interval every
ground state has magnetization $M=0$, and a state with non-zero $M$ costs at least $(\Delta-|B|)|M|$ in energy.

Our proof is a Peierls-type energy--entropy argument. Here we briefly sketch it for the repulsive Hubbard model at $B=0$ and discuss it below in detail. To show the charge gap, it will be expedient to focus on the grand canonical expectation $\langle |Q|\rangle_\mu$ where $Q = N - V$. If we can show that $\langle |Q|\rangle_\mu$ vanishes as temperature goes to zero for a finite  interval of chemical potential $\mu$, that is tantamount to showing that every ground state in that range is at half-filling, and hence the system has a charge gap. We will derive below an exact representation of $\langle |Q|\rangle_\mu$ as a sum over directed trajectories $\{\gamma\}$ of a single particle that wind around the imaginary time direction. This particle  would correspond to a doublon when the trajectory points forward and a holon when it points backward in imaginary time as illustrated in
Fig.~\ref{fig:curves}(b). Explicitly, we will show
\begin{equation}
\langle |Q|\rangle_\mu
=\frac{1}{Z(\mu)}\int \mathcal D\gamma\,w_\gamma\,\mathcal W_\mu(\gamma),
\label{eq:one-curve}
\end{equation}
where $Z(\mu)=\Tr e^{-\beta H(\mu,0)}$ is the partition function, $w_\gamma$ is the signed winding number of $\gamma$ around the imaginary-time circle, and its weight $\mathcal W_\mu(\gamma)$ encodes the motion of all electrons. The key idea is to bound $|\mathcal W_\mu(\gamma)|$ from above by $Z(\mu)g_\mu(\gamma)$, where $g_\mu(\gamma)$ is a geometrical factor that depends only on the path $\gamma$. The partition function then cancels out completely, reducing the bound to essentially a sum over self-avoiding walks of a single particle! At sufficiently large $U$, the suppression of long trajectories outweighs the entropy associated with the number of possible paths, so that the sum over paths of winding number $w$ is exponentially suppressed as $e^{-p|w|\beta}$ with $p>0$. This leads to the vanishing of $\langle |Q|\rangle_\mu$ as temperature goes to zero. A related argument employing the winding number was used in Ref.~\cite{Aizenman2004} to prove a Mott gap for hard-core bosons in a staggered potential.

Before proceeding, we note that in 1d, Lieb and Wu established a charge gap at half filling for every $U>0$ using the Bethe ansatz~\cite{Lieb68}. On bipartite lattices, Refs.~\cite{Tian1998,TianTang1999} bounded the charge gap from below by the spin gap which, however, can vanish in the thermodynamic limit, e.g., due to spin-rotation symmetry breaking. We also note Ref.~\cite{LeighPhillips2009}, which proposed a description of the Mott gap in terms of certain charged bound states.

Let's start with the repulsive model at $B=0$. We rewrite the Hamiltonian (Eq.~\eqref{eq:repulsive}) as
 $H =-\sum_{\langle ij\rangle,\sigma}
  (t_{ij}c^\dagger_{i\sigma}c_{j\sigma}+\mathrm{h.c.}) + \frac U2\sum_i(n_i-1)^2-(\mu-U/2)Q =-\sum_{\langle ij\rangle}T_{ij} + \sum_i H_i^{U}$
where $n_i=n_{i\uparrow}+n_{i\downarrow}$ and $Q=\sum_i(n_i-1)$. Here, for each bond $e=\langle ij\rangle$, we are writing
$T_e=T_{ij}=\sum_\sigma(t_{ij}c^\dagger_{i\sigma}c_{j\sigma}+\mathrm{h.c.})$, and all the onsite terms belong to $H_i^{U} =(U-\mu)P_i^d+\mu P_i^h$ where $P_i^d=n_{i\uparrow}n_{i\downarrow}$ and $P_i^h=(1-n_{i\uparrow})(1-n_{i\downarrow})$ are the projectors onto the doubly occupied (doublon) and
empty (holon) states at site $i$.
Using $Q=\sum_i(P_i^d-P_i^h)$ in the grand canonical trace gives
\begin{align}
Z(\mu)\langle|Q|\rangle_\mu
&=\Tr\!\left[\operatorname{sgn}(Q)Qe^{-\beta H}\right]\nonumber\\
&=\sum_i\Tr\!\left[\operatorname{sgn}(Q)
(P_i^d-P_i^h)e^{-\beta H}\right].
\label{eq:mark-site}
\end{align}

With an eye towards expressing Eq.~\eqref{eq:mark-site} as a
sum over trajectories of a \textit{single particle}, we employ the continuous-time path
integral~\cite{Prokofev9698b} to write $Z(\mu)=\sum_X a(X)$,
where $X$ denotes a complete many-electron hopping history with amplitude $a(X)$. The electron trajectories close up to permutations
$\pi_\uparrow,\pi_\downarrow$ of electrons of the same spin. Explicitly,
$a(X)=\operatorname{sgn}(\pi_\uparrow)
\operatorname{sgn}(\pi_\downarrow)
e^{-\int_0^\beta D(X(\tau))\dd\tau}
\prod_{i\to j}t_{ji}$, where $D$ is the on-site energy
and the product runs over all electron hops.

For a given history $X$, at any given time, each site is either singly occupied, doubly occupied or empty. The first observation is that if we follow only the doublons and holons along the imaginary time, they trace out a collection of closed, nonbranching curves~[Fig.~\ref{fig:curves}]. The lines cannot end because the doublon density minus the holon density is just the electron density relative to half filling and therefore obeys a continuity equation. Each hop either moves a doublon or a holon, or creates or annihilates one of each. With doublons followed forward and holons backward in imaginary time, each case gives a unique continuation of the line after any given hop, which leads to the nonbranching condition. At any time slice, the excess electron number $Q(X)$ equals the number of doublons minus the number of holons. Since doublons cross the slice forward and holons backward, each curve $\gamma$
contributes its signed temporal winding number $w_\gamma$ to this difference. Thus $Q(X)=\sum_{\gamma\subset X}w_\gamma$ and Eq.~\eqref{eq:mark-site} becomes $Z(\mu)\langle|Q|\rangle_\mu
=\sum_X a(X)\operatorname{sgn}(Q(X))
\sum_{\gamma\subset X}w_\gamma$. Next, we do a crucial regrouping of this sum: we fix a \textit{single} doublon--holon curve $\gamma$ and collect all histories $X$ that contain it, leading to:
\begin{align}
Z(\mu)\langle|Q|\rangle_\mu =\int\mathcal D\gamma\,w_\gamma
\underbrace{\sum_{X\supset\gamma}
	\operatorname{sgn}(Q(X))a(X)}_{\mathcal W_\mu(\gamma)}.
\label{eq:curve-regrouping}
\end{align}
Here $\int\mathcal D\gamma$ is a path integral over a single closed doublon--holon curve. For a given curve $\gamma$, its weight $\mathcal W_\mu(\gamma)$ is the signed sum of the amplitudes of all
many-electron histories that contain it. Thus  $\mathcal W_\mu(\gamma)$ already accounts for the full Hubbard dynamics on all sites other than those occupied by $\gamma$ at each imaginary time. This regrouping is valid because at fixed volume and inverse temperature, the sum is absolutely convergent \footnote{Let $D$ be the diagonal part of $H$. The sum of absolute
hopping amplitudes out of any configuration is at most
$J=4\sum_{\langle ij\rangle}|t_{ij}|$. The absolute sum over histories
with $n$ hops is bounded by $4^V e^{\beta\|D\|}(\beta J)^n/n!$,
where $\beta^n/n!$ is the integration volume of the ordered hopping
times. Since $\sum_{\gamma\subset X}|w_\gamma|\leq V$, we obtain
$\sum_X|a(X)|\sum_{\gamma\subset X}|w_\gamma|
\leq V4^V e^{\beta(\|D\|+J)}<\infty$ for every finite $V$ and $\beta$.}.

It remains to evaluate the sum over electron histories
containing a prescribed curve $\gamma$.
Its $r_\gamma$ hops divide $[0,\beta]$ into intervals
of duration $\delta_j$. In interval $j$, the curve fixes
the doublon or holon occupations on a set of sites $S_j$.
Let $P_j$ project onto these occupations.
No electron hop can touch $S_j$ during this interval,
since it would interrupt a prescribed vertical segment.
Summing all other hops during this interval therefore gives the restricted
propagator $P_j e^{-\delta_j P_jHP_j}P_j$.
Writing $H_R$ for the Hubbard Hamiltonian restricted
to sites in $R$, this propagator is
$e^{-\delta_j[(U-\mu)n_{d,j}+\mu n_{h,j}]}A_j$,
where $n_{d,j},n_{h,j}$ count the prescribed doublons
and holons, and
$A_j=P_j e^{-\delta_jH_{\Lambda\setminus S_j}}$. At each prescribed hopping time we insert the corresponding
hopping operator $T_{e_j}$. 
Consequently,
\begin{align}
\langle|Q|\rangle_\mu
&=\frac{1}{Z(\mu)}\int\mathcal D\gamma\,
w_\gamma\mathcal W_\mu(\gamma),\nonumber\\
\mathcal W_\mu(\gamma)
&=e^{-(U-\mu)\ell_+-\mu\ell_-}\nonumber\\
&\quad\times\Tr\!\left[\operatorname{sgn}(Q)
A_{r_\gamma}T_{e_{r_\gamma}}A_{r_\gamma-1}
\cdots T_{e_1}A_0\right].
\label{eq:curve-trace}
\end{align}
Here $\ell_+=\sum_j\delta_j n_{d,j}$ and
$\ell_-=\sum_j\delta_j n_{h,j}$ are the total propagation
durations as a doublon and holon, respectively, along the curve $\gamma$.  In the trace, the projectors $P_{j}$ associated with $A_j$ enforce the
occupations prescribed by $\gamma$.
Thus the weight of a single curve incorporates the sum
over all compatible many-electron histories through
the complementary Hamiltonian evolutions.
An analogous regrouping of histories was discussed in
Ref.~\cite{Aizenman2004}. Since $\ell_+-\ell_-=\beta w_\gamma$ and
$\ell_\gamma=\ell_++\ell_-$,
the on-site factor also equals
$e^{-U\ell_\gamma/2+\beta(\mu-U/2)w_\gamma}$. Figure~\ref{fig:curves}(b) illustrates this weight when the lattice consists of just three sites.

Next comes the most crucial step. Taking absolute values in Eq.~\eqref{eq:curve-trace} gives
$\langle|Q|\rangle_\mu\leq\int\mathcal D\gamma\,|w_\gamma|\,
|\mathcal W_\mu(\gamma)|/Z(\mu)$. We now use the trace H\"older inequality in an adaptive fashion for each curve $\gamma$, choosing the exponent
$\beta/\delta_j$ for each $A_j$ (Appendix~\ref{app:elementary-gap-bound}). Since $P_j$ fixes one state on each
site in $S_j$, $\Tr A_j^{\beta/\delta_j}=Z_{\Lambda\setminus S_j}(\mu)$.
Using $\sum_j\delta_j=\beta$ and $\norm{\operatorname{sgn}(Q)}\leq1$, one finds:
\begin{align}
\frac{|\mathcal W_\mu(\gamma)|}{Z(\mu)}
&\leq e^{-(U-\mu)\ell_+-\mu\ell_-}
\prod_{j=1}^{r_\gamma}\norm{P_jT_{e_j}P_{j-1}}
\nonumber\\
&\quad\times\prod_{j=0}^{r_\gamma}
\left[\frac{Z_{\Lambda\setminus S_j}(\mu)}{Z(\mu)}\right]^{\delta_j/\beta}.
\label{eq:normalized-trace}
\end{align}
By Peierls' inequality, $Z_{\Lambda\setminus S}(\mu)\leq Z(\mu)$, so each ratio in
Eq.~\eqref{eq:normalized-trace} is at most one. We therefore have
$\langle|Q|\rangle_\mu \leq \int_{w_\gamma\ne0}\mathcal D\gamma\,
|w_\gamma| e^{-U\ell_\gamma/2+\beta(\mu-U/2)w_\gamma}
\prod_{j=1}^{r_\gamma}\norm{P_jT_{e_j}P_{j-1}}$. Thus,  \textit{the partition function has completely dropped out} and we have bounded $\langle|Q|\rangle_\mu$ by a sum over the closed space-time trajectories of a \textit{single} particle.  One can easily show that the projected hopping $P_jT_{e_j}P_{j-1}$ has norm $|t_{e_j}|$
when a doublon or holon moves, and $\sqrt{2}|t_{e_j}|$ when a
doublon--holon pair is created or annihilated,
the latter arising from the two orthogonal spin
configurations. Substituting these norms and grouping the curves by their winding gives
\begin{equation}
\langle|Q|\rangle_\mu
\leq \sum_{k\ne0} e^{\beta(\mu-U/2)k}|k|
\int_{w_\gamma=k}\mathcal D\gamma\,F(\gamma),
\label{eq:positive-curve-sum}
\end{equation}
where $F(\gamma)=e^{-U\ell_\gamma/2}
(\sqrt{2})^{\#(d\leftrightarrow h)}
\prod_{j=1}^{r_\gamma}|t_{e_j}|$. Here $\#(d\leftrightarrow h)$ counts how many times $\gamma$ switches
from a doublon segment to a holon segment or vice versa.

We still need to tackle the sum over an infinite number of paths for the single particle in Eq.~\eqref{eq:positive-curve-sum}. For each winding $k>0$, we first seek a bound on the factor $k\int_{w_\gamma=k}\mathcal D\gamma\,F(\gamma)$ in
Eq.~\eqref{eq:positive-curve-sum} proportional to $e^{-pk\beta}$. We will determine the range of $p>0$ for which the proportionality constant can be chosen independently of $k$ and $\beta$. A useful way to introduce the parameter $p$ is to write $e^{-U\ell_\gamma/2}
=e^{-p k \beta}
e^{-(U/2-p)\ell_+-(U/2+p)\ell_-}$. Since all the weights are non-negative, we can further bound the sum from above by allowing walks to intersect themselves, which significantly simplifies the analysis. Summing over all $V$ possible starting sites then gives a spatial hopping sum of at most $VW^r$ for $r$ hops. After bounding the integrals over the interval lengths, one is left with  a two-by-two transfer matrix corresponding to the two directions (forward and backward) in imaginary time. Summing the powers of this matrix over the number of hops gives
$k\int_{w_\gamma=k}\mathcal D\gamma\,F(\gamma)\leq V C(p)e^{-pk\beta}$,
where $C(p)$ is independent of $k$, $\beta$, and $V$.
For $U/2>(1+\sqrt2)W$, $C(p)$ is finite precisely for
$0<p<\Delta$, where $\Delta=\sqrt{(U/2-W)^2-2W^2}$
(Appendix~\ref{app:elementary-gap-bound}).
Following a curve of winding $-k$ in reverse gives the same bound.
For either sign the chemical-potential factor is at most $e^{\beta|\mu-U/2|k}$.
Summing over $k\ge1$ gives
$\langle|Q|\rangle_\mu/V\leq 2C(p)/[e^{\beta(p-|\mu-U/2|)}-1]$
for $|\mu-U/2|<p<\Delta$. For $W>0$, $C(p)$
grows as $1/(\Delta-p)$ as $p$ approaches $\Delta$. At low temperature,
the optimal choice to leading order is $p=\Delta-1/\beta$, giving an
upper bound proportional to $\beta e^{-\beta(\Delta-|\mu-U/2|)}$.

Taking $\beta\to\infty$ at fixed $V$, we conclude that every ground state is at half-filling throughout $|\mu-U/2|<\Delta$. Since shifting $\mu$ from $U/2$
changes the energy in sector $Q=q$ by $-(\mu-U/2)q$, we have
$E_0(V+q)-E_0(V)\geq(\mu-U/2)q$ throughout this interval. Taking $\mu$
to $U/2+\Delta$ for $q>0$ and to $U/2-\Delta$ for $q<0$ gives
$E_0(V+q)-E_0(V)\geq\Delta|q|$. The bound is uniform in volume and
requires no assumption about the nature of the spin state (magnetic
order, a spin liquid, etc.).   Note that $\Delta$ bounds the energy cost per added
or removed electron, so the conventional charge gap usually defined as
$\Delta_c=E_0(V+1)+E_0(V-1)-2E_0(V)$ satisfies
$\Delta_c\geq 2\Delta$.  Taylor expanding our bound at large $U/W$ gives $
2\Delta=U-2W-\frac{4W^2}{U}
+O(W^3/U^2)$, consistent with the usual picture of the atomic gap being reduced by the broadening of the ``Hubbard bands''~\cite{fazekas1999lecture,Arovas2022}. In one dimension ($W=2t$), our bound agrees through linear order in $W$ with the exact Bethe-ansatz result~\cite{Lieb68}, $\Delta_c^{\rm exact}
=U- 2 W + 2 \ln(2)\frac{W^2}{U}
+O(W^4/U^3)$. 

Above, we obtained a low-temperature bound on $\langle|Q|\rangle_\mu$ proportional to $\beta e^{-\beta(\Delta-|\mu-U/2|)}$. We can actually get rid of the prefactor $\beta$ by obtaining a tighter bound on the contribution of walks of a given winding number. To this end, we relate the random walk to a telegraph process~\cite{goldstein1951diffusion,kac1974stochastic}, in which a particle moves at unit speed along the unwrapped imaginary-time axis and reverses direction at random at rate $\sqrt{2}W$. Its known
solution~\cite{SinghKundu2019} gives, for $|\mu-U/2|<\Delta$
(Appendix~\ref{app:telegraph-thermal-bound}),
\begin{equation}
\frac{\langle|Q|\rangle_\mu}{V}
\leq\frac{1+(U/2-W)/\Delta}
{e^{\beta(\Delta-|\mu-U/2|)}-1}.
\label{eq:thermal-bound}
\end{equation}
Thus both arguments give the same zero-temperature charge-gap bound under the same condition $U/2>(1+\sqrt{2})W$. As an aside, the argument also generalizes to the ``extended Hubbard model'' for lattice models where one
adds a nearest-neighbor interaction $v\sum_{\langle ij\rangle}(n_i-1)(n_j-1)$.  On a lattice with at most
$z$ neighbors per site, this interaction can lower the $U/2$ cost per
unit length of a winding path by at most $z|v|$. Thus, for the extended Hubbard model at $B=0$ and $\mu=U/2$, if $U/2>z|v|+(1+\sqrt2)W$, the energy cost per added or
removed electron is at least $\Delta=\sqrt{(U/2-z|v|-W)^2-2W^2}$
(Appendix~\ref{app:extended-charge}).

Let us now discuss the bound for the repulsive model in the presence of the Zeeman field. The only change we need to make in the above argument is as follows. At $B=0$ we used $Z_{\Lambda\setminus S}\leq Z_\Lambda$ to bound
the weight of each curve. In a Zeeman field the same comparison gives
$Z_{\Lambda\setminus S}\leq e^{-\beta|B|\,|S|}Z_\Lambda$, since
on the full graph each site in $S$ can carry a single electron of
Zeeman energy $-|B|$. A doublon or holon has zero Zeeman energy.
Thus an interval of duration $\delta_j$ with the curve occupying
the sites $S_j$ contributes an extra factor $e^{-|B|\,|S_j|\delta_j}$.
Since $\sum_j |S_j|\delta_j=\ell_\gamma$, this corresponds to increasing the string tension of a curve from $U/2$ to
$U/2+|B|$, resulting in Eq.~\eqref{eq:charge-bound}.

As discussed above, the Mott gap reflects the exponential suppression of doublon--holon paths that wind around the imaginary-time circle. What is the signature of paths that wind around a \textit{spatial} cycle? As argued perturbatively in Ref.~\cite{Kohn64}, sensitivity to boundary conditions arises from processes that transport charge around the system \footnote{Kohn's argument assumes, without establishing,  convergence of the perturbation series at a rate independent of the system size. Our results neither establish its convergence nor require it.}. In our representation, the net charge transported around a spatial cycle is simply the sum of the spatial winding numbers of the doublon--holon paths. For a Hubbard model with finite-range hopping, winding once around a cycle of length $L$ requires a number of hops that grows at least linearly with $L$. In Appendix~\ref{app:spatial} we show that, for the half-filled repulsive Hubbard model at $B=0$ in the same strong-coupling regime as above, changing the
boundary condition in one direction from periodic to antiperiodic on a torus of linear size $L$
shifts the ground-state energy by at most $C A_\perp e^{-cL}$, where $A_\perp$ is the cross-sectional area of the system perpendicular to the twist direction while $c \sim \log(U/W), C>0$ are independent of $L$. In 1d, this exponential insensitivity to boundary conditions was established for every $U>0$ in Ref.~\cite{StaffordMillis1993} using the Bethe ansatz.

We now turn to the attractive Hubbard model, with the same hopping as before and an on-site attraction $-U$, where $U>0$. The roles of spin and charge are now exchanged in our argument, as are those of the Zeeman field and the chemical potential. An empty site and a doubly occupied
site both have spin zero, so any spin imbalance $M=N_\uparrow-N_\downarrow$ must be carried by singly occupied sites. By following their motion, we show that the energy cost of a spin imbalance grows at least linearly
with $|M|$. Just as sufficiently strong repulsion gives a half-filling plateau around $\mu=U/2$ at every fixed $B$, sufficiently strong attraction gives a zero-magnetization plateau around $B=0$ at every fixed $\mu$. Both results hold on any graph.

More precisely, at fixed chemical potential $\mu$ and zero magnetic field, let $E_\mu(M)$
be the lowest energy among all states with spin imbalance $M$, allowing
all particle numbers. With the convention of Eq.~\eqref{eq:repulsive},
the attractive on-site term is $-U n_{i\uparrow}n_{i\downarrow}-\mu(n_i-1)$.
An empty, singly occupied, or doubly occupied site thus has energy
$\mu$, $0$, or $-U-\mu$, respectively. A single occupation lies
$\varepsilon_\mu=-\min(\mu,-U-\mu)=U/2+|\mu+U/2|$ above the lower of
the empty and doubly occupied states. Whenever
$\varepsilon_\mu>(1+\sqrt2)W$, we obtain, for every $M$,
\begin{equation}
E_\mu(M)-E_\mu(0)\ge\Delta_\mu |M|,
\quad \Delta_\mu=\sqrt{(\varepsilon_\mu-W)^2-2W^2}.
\label{eq:spin-bound}
\end{equation}
Since $\varepsilon_\mu\ge U/2$, the condition $U>2(1+\sqrt2)W$
suffices at every chemical potential.

Equation~\eqref{eq:spin-bound} gives a lower bound on the energy in terms of the spin imbalance $M$ (recall that
$M=N_\uparrow-N_\downarrow=2S^z$). Now consider a state of total spin $S$. At zero field, all members of its spin multiplet have the same energy, so we can apply the bound to the member with $S^z=S$. This gives an energy of at least $E_\mu(0)+2S\Delta_\mu$ for the entire multiplet. Thus every multiplet with $S>0$ lies above the ground-state energy, and every ground state is a singlet.  Lieb established this singlet
property for any  attraction strength at fixed even particle number on a connected graph with real hopping~\cite{Lieb89}. At sufficiently strong attraction, our result gives a quantitative lower bound on the energy of every $S>0$ multiplet at fixed $\mu$, even for complex hopping. The same inequality also gives a lower bound on the cost of adding or removing one electron. Every ground state has $M=0$ and hence an even number of electrons. Adding or removing one electron gives $|M|=1$, so at fixed $\mu$ and zero field this costs at least
$\Delta_\mu$. At strong attraction and low density, Ref.~\cite{Goto} obtained a positive lower bound on the root-mean-square excitation energy
$\|(H-E_{\rm GS})\psi\|/\|\psi\|$ for a class of single-electron addition states
$\psi=\sum_x\alpha_x c^\dagger_{x\uparrow}\ket{\rm GS}$. Such a bound does not exclude spectral weight at arbitrarily low excitation energies. For instance,
a local electron-addition state in a gapless noninteracting metal generally has a nonzero root-mean-square excitation energy. In contrast, Eq.~\eqref{eq:spin-bound} bounds the bottom of the spectrum in each spin-imbalance sector, independently of the form of the excited state.

The proof follows essentially the same steps as in the repulsive case, with singly occupied up- and down-spin sites playing the roles of doublons and holons, respectively. The total winding now measures $M$ rather than $Q$. The same calculation then goes through with $U/2$ replaced by $\varepsilon_\mu$ and $\mu-U/2$ by $B$ (Appendix~\ref{app:attractive}). While our argument applies to any graph, for real hopping on a bipartite lattice the spin-gap bound also follows directly from the repulsive charge-gap bound by a particle--hole transformation on the down spins, which exchanges $Q$ and $M$~\cite{Shiba}.

We also find exponential spatial decay of the single-particle Green's
function $G_{ij,\sigma}(\tau)=\langle c_{i\sigma}(\tau)c^\dagger_{j\sigma}\rangle$
at every temperature in the parameter regimes where we prove the aforementioned charge gap
for repulsion or a spin gap for attraction. The two electron insertions
select an open path from $j$ to $i$, made of doublon and holon segments
for repulsion and of unpaired spin segments for attraction. This path
requires at least $d(i,j)$ hops, where $d(i,j)$ is the distance on the
hopping graph. For example, for repulsion at $B=0$ and $\mu=U/2$, we obtain
$|G_{ij,\sigma}(\tau)|\le C_{\kappa,\beta}\,e^{-\kappa d(i,j)}$
for every $0<\kappa<\ln\!\big[U/(2(1+\sqrt{2})W)\big]$,
with a prefactor independent of $i$, $j$, $\tau$, and system size
(Appendix~\ref{app:green-function}).
Since $\kappa$ is independent of temperature and $C_{\kappa,\beta}$ stays
finite as $\beta\to\infty$, the exponential decay persists whether we take
the thermodynamic limit before or after the zero-temperature limit.

Although the bounds we obtain are not optimal, as indicated by DMRG studies~\cite{ShirakawaEtAl2017,SzaszEtAl2020,SunZhu2021,EhlersEtAl2018}, the remarkable aspect of our result is that one can obtain a rigorous bound at all without assuming anything about the many-body spectral gap, the nature of spin-sector physics, or specifics of the underlying graph. It would be interesting to explore whether a similar reduction to a single-particle problem can yield rigorous results for some degrees of freedom in other many-body systems where the remaining degrees of freedom may be gapless~\cite{MoonEtAl1995,KuklovSvistunov2003,PuEtAl2024,LemmNachtergaele2025}.

\textbf{Acknowledgments:}
I thank Bruno Nachtergaele, Hal Tasaki and especially John McGreevy for comments on the manuscript. T.G. is supported by the National Science Foundation under Grant No. DMR-2521369.

\textbf{AI usage statement:}
Astra 6.0 (OpenAI) was used interactively to assist in developing the proof technique and finding useful results from the prior literature. The author developed the proof through a combination of heuristics, pen-and-paper calculations, interactions with AI,  and a variety of analytical and numerical checks (sometimes with the help of Codex and Mathematica).

\bibliography{corr}

\appendix
\begin{onecolumngrid}
\section{Details of the bounds on charge and spin gaps}\label{app:hubbard-gaps}

\subsection{Derivation of the charge-gap bound for the repulsive Hubbard model}
\label{app:elementary-gap-bound}

We first derive the charge gap for the repulsive model at zero field. Our starting point is the ``winding identity'',
Eq.~\eqref{eq:curve-trace},
$\langle|Q|\rangle_\mu = \int\mathcal D\gamma\,w_\gamma
\mathcal W_\mu(\gamma)/Z$. The key idea is to first use the elementary bound $\langle|Q|\rangle_\mu\le\int\mathcal D\gamma\,|w_\gamma|
|\mathcal W_\mu(\gamma)|/Z$, and then apply the trace H\"older inequality to each of the terms $|\mathcal W_\mu(\gamma)|$ in an adaptive way. First, recall the trace H\"older inequality:
\begin{equation}
 \big|\Tr(X_1\cdots X_n)\big|\le\prod_{m=1}^n\|X_m\|_{p_m},
 \qquad 1\le p_m\le\infty,\qquad \sum_{m=1}^n\frac{1}{p_m}=1.
 \label{eq:app-trace-holder}
\end{equation}
Here $\|X\|_p=(\Tr[(X^\dagger X)^{p/2}])^{1/p}$ is the Schatten norm
for finite $p$, and $\|X\|_\infty$ is the largest singular value of $X$
(the operator norm). Using $A_j=P_jA_jP_j$, we can rewrite the weight of a curve (Eq.~\eqref{eq:curve-trace}) as
\begin{equation}
\mathcal W_\mu(\gamma)
=e^{-(U-\mu)\ell_+-\mu\ell_-}
\Tr\!\left[
\operatorname{sgn}(Q)
A_{r_\gamma}
(P_{r_\gamma}T_{e_{r_\gamma}}P_{r_\gamma-1})
A_{r_\gamma-1}
\cdots
A_1(P_1T_{e_1}P_0)A_0
\right].
\end{equation}
We take \(p=\infty\) for the projected hops as well as for \(\operatorname{sgn}(Q)\), so the latter simply drops out of the bound. The key is to choose the exponent for each \(A_j\) to be \(p_j=\beta/\delta_j\), which satisfies $\sum_j 1/p_j=1$ since $\sum_j\delta_j=\beta$. With this choice,
\begin{equation}
\|A_j\|_{\beta/\delta_j}
=\left(\Tr P_j e^{-\beta H_{\Lambda\setminus S_j}}\right)^{\delta_j/\beta}
=Z_{\Lambda\setminus S_j}^{\delta_j/\beta},
\end{equation}
where we used that $P_j$ commutes with $H_{\Lambda\setminus S_j}$ and fixes a unique state on each site in $S_j$. Thus, although the different $A_j$ correspond to different propagation durations, all the resulting partition functions are evaluated at the same inverse temperature $\beta$. Dividing by $Z=\prod_j Z^{\delta_j/\beta}$, we obtain
\begin{equation}
\frac{|\mathcal W_\mu(\gamma)|}{Z}
\le e^{-U\ell_\gamma/2+\beta(\mu-U/2)w_\gamma}
\prod_{j=1}^{r_\gamma}\|P_j T_{e_j}P_{j-1}\|
\prod_{j=0}^{r_\gamma}\left(\frac{Z_{\Lambda\setminus S_j}}{Z}\right)^{\delta_j/\beta}.
\label{eq:app-normalized-curve}
\end{equation}

We will now show that $Z_{\Lambda\setminus S}\le Z$ for any subset of sites $S$. Consider an eigenstate $\ket{a}$ of $H_{\Lambda\setminus S}$ with energy $E_a$, and construct a state $\ket{\tilde a}$ on the full lattice by placing a spin-up electron on each site in $S$. Since these sites have zero onsite energy and the expectation value of all hopping terms involving them vanishes, $\langle\tilde a|H|\tilde a\rangle=E_a$. Using the convexity of $e^{-\beta x}$ and the orthonormality of the states $\ket{\tilde a}$, we obtain
\begin{equation}
Z_{\Lambda\setminus S}
=\sum_a e^{-\beta E_a}
=\sum_a e^{-\beta\langle\tilde a|H|\tilde a\rangle}
\le\sum_a\langle\tilde a|e^{-\beta H}|\tilde a\rangle
\le Z. \label{eq:Peierls-inequality}
\end{equation}
Therefore,  $\frac{|\mathcal W_\mu(\gamma)|}{Z}
\le e^{-U\ell_\gamma/2+\beta(\mu-U/2)w_\gamma}
\prod_{j=1}^{r_\gamma}\|P_j T_{e_j}P_{j-1}\|$ and the partition functions completely drop out.

To evaluate the projected hopping norms $\|P_j T_{e_j}P_{j-1}\|$, let's order the fermion modes as
$i\uparrow,i\downarrow,j\uparrow,j\downarrow$. A hop that moves a doublon
gives $T_{ij}\ket{d,\sigma}=-t_{ij}^*\ket{\sigma,d}$, and one that moves
a holon gives $T_{ij}\ket{\sigma,h}=t_{ij}^*\ket{h,\sigma}$.
In either case the two choices of $\sigma$ give orthogonal final states,
so the projected hop has norm $|t_{ij}|$. On the other hand, for pair annihilation,
$T_{ij}\ket{d,h}=t_{ij}^*(\ket{\uparrow,\downarrow}-\ket{\downarrow,\uparrow})$. The projected hop therefore has norm $\sqrt2|t_{ij}|$, as does its adjoint, which creates the pair. Grouping by winding gives
\begin{equation}
\langle|Q|\rangle_\mu
\leq \sum_{k\ne0} e^{\beta(\mu-U/2)k}|k|
\int_{w_\gamma=k}\mathcal D\gamma\,F(\gamma),
\label{eq:elementary-start}
\end{equation}
where $F(\gamma)=e^{-U\ell_\gamma/2}
(\sqrt2)^{\#(d\leftrightarrow h)}
\prod_{j=1}^{r_\gamma}|t_{e_j}|$. 

To bound the above integral, it will be convenient to consider curves with a specified starting point in space-time. Consider first curves of positive winding \(k>0\). Since any such curve crosses \(\tau=0\) at least \(k\) times as a doublon, denoting the number of such crossings by \(n_d^\gamma(0)\), we have
\begin{align}
k\int_{w_\gamma=k}\mathcal D\gamma\,F(\gamma)
\leq \int_{w_\gamma=k}\mathcal D\gamma\,
n_d^\gamma(0)F(\gamma)
=\sum_{x\in\Lambda}
\int_{\substack{w_\gamma=k\\d\ {\rm at}\ (x,0)}}
\mathcal D\gamma\,F(\gamma).
\label{eq:elementary-crossing-bound}
\end{align}
In the last expression, a curve with several doublon crossings contributes once for each such crossing.

We would now like to extract a factor $e^{-pk\beta}$ from the bound on the above sum, with a prefactor independent of $k$ and $\beta$, for as large a value of $p$ as possible.  The larger the value of \(p\) for which we can establish such a bound, the wider the interval of chemical potential over which \(\langle|Q|\rangle_\mu\) vanishes at zero temperature. To this end, using $\ell_+-\ell_-=k\beta$, we write
\begin{equation}
e^{-U\ell_\gamma/2}
=e^{-pk\beta}e^{-a_+\ell_+-a_-\ell_-},
\qquad a_\pm=U/2\mp p,
\label{eq:elementary-extract}
\end{equation}
where $0<p<U/2$. Consequently,
\begin{align}
\sum_{x\in\Lambda}
\int_{\substack{w_\gamma=k\\d\ {\rm at}\ (x,0)}}
\mathcal D\gamma\,F(\gamma)
=e^{-pk\beta}\sum_{x\in\Lambda}
\int_{\substack{w_\gamma=k\\d\ {\rm at}\ (x,0)}}
\mathcal D\gamma\,
e^{-a_+\ell_+-a_-\ell_-}
(\sqrt2)^{\#(d\leftrightarrow h)}
\prod_{j=1}^{r_\gamma}|t_{e_j}|.
\label{eq:elementary-extracted-sum}
\end{align}

Starting at $(x,0)$, a curve with $r$ hops is specified by
its successive spatial sites $x_0=x,x_1,\ldots,x_r=x$,
its directions of propagation in imaginary time
$\sigma_0,\ldots,\sigma_r=\pm1$, and the corresponding
propagation durations $s_0,\ldots,s_r$.
Here $\sigma_j=+1$ for a doublon segment and $-1$ for a
holon segment, with $\sigma_0=\sigma_r=+1$.
The durations satisfy $\sum_{j=0}^r s_j=\ell_\gamma,
\sum_{j=0}^r\sigma_j s_j=k\beta$. In particular, the winding constraint fixes the final duration $s_r=k\beta-\sum_{j=0}^{r-1}\sigma_j s_j$. The first $r$ durations determine the hopping times on the
thermal circle through their cumulative signed sums modulo
$\beta$. Since the segments of an actual curve do not overlap,
each duration lies in $(0,\beta]$.
For fixed spatial sites and time directions, the change of
variables from the hopping times to the first $r$ durations
has unit absolute Jacobian. This is because locally the transformation to hopping times in traversal order is triangular with diagonal entries $\sigma_j=\pm1$, and arranging these times in chronological order merely permutes them.

Equation~\eqref{eq:elementary-extracted-sum} therefore becomes
\begin{align}
&\sum_{x\in\Lambda}
\int_{\substack{w_\gamma=k\\d\ {\rm at}\ (x,0)}}
\mathcal D\gamma\,F(\gamma)
\nonumber\\
&\quad=e^{-pk\beta}
\sum_{x\in\Lambda}\sum_{r=0}^\infty
\sum_{\substack{x_1,\ldots,x_r\\
		x_r=x_0=x\\x_j\sim x_{j-1}}}
\sum_{\substack{\sigma_0,\ldots,\sigma_r=\pm1\\
		\sigma_0=\sigma_r=+1}}
\prod_{j=1}^r
\left[
(\sqrt2)^{\mathbf{1}_{\{\sigma_j\ne\sigma_{j-1}\}}}
|t_{x_{j-1}x_j}|
\right]
\int_{\rm admissible}
\dd s_0\cdots\dd s_{r-1}\,
e^{-\sum_{j=0}^r a_{\sigma_j}s_j}.
\label{eq:elementary-duration-sum}
\end{align}
Here the admissible integration domain consists of durations
for which the specified sites and directions form a
nonoverlapping closed curve of winding $k$ on the thermal
circle. The \(r=0\) case corresponds to a static doublon with winding \(k=1\) and \(s_0=\beta\), and there is no integration over the duration.

For \(r\geq 1\), the final duration \(s_r\) is fixed by the winding constraint, and its propagation factor \(e^{-a_+s_r}\) is at most one. We can therefore drop this factor and, after relaxing the non-intersection and closure constraints, extend the integrals over the remaining \(r\) durations to infinity:
\begin{equation}
\int_{\rm admissible} e^{-\sum_{j=0}^r a_{\sigma_j}s_j}\,
\dd s_0\cdots\dd s_{r-1}
\leq \prod_{j=0}^{r-1}\left(\int_0^\infty e^{-a_{\sigma_j}s_j}\,\dd s_j\right)
=\prod_{j=0}^{r-1}\frac{1}{a_{\sigma_j}}.
\label{eq:elementary-duration-integral}
\end{equation}
Here we no longer impose that a winding-$k$ walk has net displacement $k\beta$.

After integrating over the durations, the sum over spatial paths can be carried out independently for each choice of the time directions \(\{\sigma_j\}\). Defining \(K_{ij}=|t_{ij}|\), and zero otherwise, we have
\begin{align}
\sum_{x\in\Lambda}
\sum_{\substack{x_1,\ldots,x_r\\x_r=x_0=x}}
\prod_{j=1}^r K_{x_{j-1}x_j}
=\sum_{x\in\Lambda}(K^r)_{xx}
=\Tr K^r
\leq VW^r,
\label{eq:elementary-spatial-sum}
\end{align}
where $W=\|K\|_{\rm op}$. Thus a hop starting in direction $\sigma$
contributes $W/a_\sigma$ to the bound, with an extra factor of $\sqrt2$
if it reverses direction. These are the entries of the transfer matrix
\begin{equation}
M_{\sigma\sigma'}(p)
=\frac{W(\sqrt2)^{\mathbf{1}_{\{\sigma'\ne\sigma\}}}}
{a_\sigma},
\qquad
M(p)=
\begin{pmatrix}
W/a_+ & \sqrt2W/a_+\\
\sqrt2W/a_- & W/a_-
\end{pmatrix}.
\label{eq:elementary-matrix}
\end{equation}
Since the walk starts and ends moving upward in imaginary time, summing over the directions of propagation for \(r\) hops gives \((M(p)^r)_{++}\). Summing over the number of hops, we therefore obtain
\begin{align}
\sum_{x\in\Lambda}
\int_{\substack{w_\gamma=k\\d\ {\rm at}\ (x,0)}}
\mathcal D\gamma\,F(\gamma)
\leq Ve^{-pk\beta}\sum_{r=0}^\infty(M(p)^r)_{++}
=Ve^{-pk\beta}[(I-M(p))^{-1}]_{++},
\label{eq:elementary-geometric-series}
\end{align}
where the last equality holds provided both eigenvalues
of $M(p)$ have magnitude less than one.

For $W>0$, the matrix in Eq.~\eqref{eq:elementary-matrix}
has negative determinant, $\det M(p)=-\frac{W^2}{a_+a_-}<0$, and positive trace. Its two eigenvalues therefore satisfy $\lambda_-<0<\lambda_+$ and $|\lambda_-|<\lambda_+$. The geometric series converges if and only if $\lambda_+<1$. Since $1-\lambda_->0$, this condition is equivalent to
\begin{align}
\det(I-M(p))
&=\left(1-\frac{W}{a_+}\right)
\left(1-\frac{W}{a_-}\right)
-\frac{2W^2}{a_+a_-}
\nonumber\\
&=\frac{(U/2-W)^2-2W^2-p^2}
{(U/2)^2-p^2}>0.
\label{eq:elementary-convergence}
\end{align}
The denominator is positive since $0<p<U/2$.
Thus, provided $U/2>(1+\sqrt2)W$, the series converges
for every $0<p<\Delta$, where
\begin{equation}
\Delta=\sqrt{(U/2-W)^2-2W^2}.
\end{equation}
For completeness, the case $W=0$ gives $M(p)=0$ and
$\Delta=U/2$ directly.
Inverting the matrix explicitly gives
\begin{align}
C(p)
\equiv [(I-M(p))^{-1}]_{++}
=\frac{1-W/a_-}{\det(I-M(p))}
=\frac{(U/2-p)(U/2+p-W)}{\Delta^2-p^2}.
\label{eq:elementary-prefactor}
\end{align}
In particular, $C(p)$ is finite for $0<p<\Delta$
and independent of $k,\beta$, and $V$ at fixed $U,W$.

Combining Eqs.~\eqref{eq:elementary-crossing-bound}
and~\eqref{eq:elementary-geometric-series} gives $k\int_{w_\gamma=k}\mathcal D\gamma\,F(\gamma)
\leq VC(p)e^{-pk\beta}$. For winding $-k$, we likewise count holon crossings of $\tau=0$
instead of doublon crossings and traverse the curves in
reverse. The reversed curves start and end moving upward
and have net displacement $k\beta$.
Since $F(\gamma)$ is invariant under reversal of traversal,
the same calculation gives the same contribution, namely, $k\int_{w_\gamma=-k}\mathcal D\gamma\,F(\gamma)
\leq VC(p)e^{-pk\beta}$. Substituting these bounds into Eq.~\eqref{eq:elementary-start},
we obtain
\begin{align}
\frac{\langle|Q|\rangle_\mu}{V}
&\leq 2C(p)\sum_{k=1}^\infty
e^{-pk\beta}\cosh[\beta(\mu-U/2)k]
\nonumber\\
&\leq 2C(p)\sum_{k=1}^\infty
e^{-\beta(p-|\mu-U/2|)k}
\nonumber\\
&=\frac{2C(p)}
{e^{\beta(p-|\mu-U/2|)}-1},
\qquad |\mu-U/2|<p<\Delta.
\label{eq:elementary-thermal-bound}
\end{align}
Since \(C(p)\propto1/(\Delta-p)\) as \(p\) approaches \(\Delta\) for \(W>0\), choosing \(p=\Delta-1/\beta\) gives a low-temperature bound proportional to \(\beta e^{-\beta(\Delta-|\mu-U/2|)}\). Thus at fixed volume and $|\mu-U/2|<\Delta$, the bound vanishes as
$\beta\to\infty$, so every ground state is at half filling.

Let $E_0(V+q)$ denote the lowest energy in the sector with
$V+q$ electrons at $\mu=U/2$.
Since changing the chemical potential to $\mu$ shifts
the energy in this sector by $-(\mu-U/2)q$, the half-filling
plateau implies $E_0(V+q)-E_0(V)\geq(\mu-U/2)q$
for every $|\mu-U/2|<\Delta$. Taking the supremum over this interval gives
\begin{equation}
E_0(V+q)-E_0(V)\geq\Delta|q|.
\end{equation}

\subsubsection{A sharper finite-temperature bound from the telegraph process}
\label{app:telegraph-thermal-bound}

We can get rid of the prefactor $\beta$ in the above bound by keeping the
constraint that a winding-$k$ walk has net displacement $k\beta$. Let
\[
S_k\equiv
\sum_{x\in\Lambda}
\int_{\substack{w_\gamma=k\\ d\ {\rm at}\ (x,0)}}
\mathcal D\gamma\,F(\gamma).
\]
As before, for a walk with $r$ hops we sum over all possible sequences
of sites visited by the walk, which by Eq.~\eqref{eq:elementary-spatial-sum}
is bounded by $VW^r$, and we continue to relax the non-intersection constraint. Writing
$L=\sum_{j=0}^r s_j$ for the total length of the walk and $m$ for the
number of reversals, we have
$F(\gamma)=e^{-UL/2}(\sqrt2)^m\prod_{j=1}^r|t_{e_j}|$,
while the durations are constrained by
$\sum_{j=0}^r\sigma_j s_j=k\beta$. Now fix $L$ and the positions of the $m$ reversals along the walk, and let $n$ be the number of remaining hops, which leave the direction of
propagation unchanged. Integrating over their ordered positions gives
$L^n/n!$, so their total contribution is
$\sum_{n\geq0}(WL)^n/n!=e^{WL}$. Each reversal contributes instead
$b=\sqrt2 W$. Thus, after summing over the non-reversing hops, a walk
of length $L$ with $m$ reversals has weight
$e^{-(U/2-W)L}b^m$.

We have now reduced the problem to a one-dimensional walk
along the unwrapped imaginary-time axis. For a fixed total length \(L\),
the only remaining degrees of freedom are the locations of the reversals. Interestingly, this is precisely a ``telegraph process''~\cite{goldstein1951diffusion,kac1974stochastic},
in which a particle moves at unit speed along a line and reverses direction at random at rate \(b\). Since the particle moves at unit speed, a walk of total length $L$ corresponds to a realization of the telegraph process over a time interval $L$. For this process, the joint probability density for \(m\) reversals at specified ordered positions along a walk of length \(L\) is
\(e^{-bL}b^m\). Our aforementioned weight can therefore be written as \(e^{-\alpha L}e^{-bL}b^m\), where
\(\alpha=U/2-W-b\). Let $P_{\sigma\sigma'}(s,L)$ denote the probability density for a particle that starts at the origin moving in direction $\sigma$ to be at displacement $s$ and moving in direction $\sigma'$ at time $L$. Since our original sum includes walks of all total lengths \(L\), we must also integrate over \(L\). Defining
\begin{equation}
R_{\sigma\sigma'}(s)=\int_0^\infty e^{-\alpha L}P_{\sigma\sigma'}(s,L)\,\dd L,
\qquad \alpha=U/2-W-b,
\end{equation}
we therefore have
\begin{equation}
k\int_{w_\gamma= k}\mathcal D\gamma\,F(\gamma)
\leq VR_{++}(k\beta),\qquad k>0.
\end{equation}
The same bound holds for winding $-k$ upon reversing the traversal direction. We calculate \(R_{++}(s)\) through its Laplace transform $\tilde{R}(p) = \int_{-\infty}^\infty \dd s\,e^{ps}R_{++}(s)$. The advantage is that the Laplace transform involves integrating over \(s\), and therefore, we no longer have to impose a fixed net
displacement in its calculation. Multiplying the weight of the walk by \(e^{ps}\) changes the propagation factor on each segment to
\(e^{-a_{\sigma_j}s_j}\), where \(a_\sigma=U/2-\sigma p\).
Since we now integrate over \(s\), we can perform the
same calculation as in Eq.~\eqref{eq:elementary-duration-integral}
for all \(r+1\) segments, obtaining a factor
\(1/a_{\sigma_j}\) for each.  The \(r\) hops are summed by the same
transfer matrix \(M(p)\) as above, while the final segment gives an
additional factor \(1/a_+\). Thus, for \(|p|<\Delta\),
$\tilde{R}(p) = \int_{-\infty}^\infty \dd s\,e^{ps}R_{++}(s)
=\frac{1}{a_+}\sum_{r=0}^\infty(M(p)^r)_{++}
=\frac{C(p)}{a_+}
=\frac{U/2-W+p}{\Delta^2-p^2}$. Inverting the transform for $s>0$, we obtain $R_{++}(s)=\frac{U/2-W+\Delta}{2\Delta}e^{-\Delta s}$,
which can also be obtained from the known solution of the telegraph process~\cite{SinghKundu2019}. Summing over windings as in Eq.~\eqref{eq:elementary-thermal-bound}, we obtain
\begin{equation}
\frac{\langle|Q|\rangle_\mu}{V}
\leq\frac{1+(U/2-W)/\Delta}{e^{\beta(\Delta-|\mu-U/2|)}-1},
\qquad |\mu-U/2|<\Delta.
\label{eq:app-sharp-thermal}
\end{equation}

\subsubsection{Charge gap in a Zeeman field}\label{app:zeeman-charge}

We now include the uniform Zeeman term $-B(N_\uparrow-N_\downarrow)$. Since a doublon and a holon both have zero magnetization, the field enters the curve bound through the partition-function ratios in Eq.~\eqref{eq:app-normalized-curve}. We proceed as in the comparison of partition functions at zero field (see text around Eq.\eqref{eq:Peierls-inequality}): for each
eigenstate of \(H_{\Lambda\setminus S}\), we extend it to the full lattice by placing one electron on every site in \(S\), now choosing its spin to align with the field. The energy expectation of each extended state is thus lowered by $|B||S|$, giving $Z_{\Lambda\setminus S}(\mu,B)/Z(\mu,B)\le e^{-\beta|B||S|}$. Consequently,
\begin{equation}
\prod_j\left(\frac{Z_{\Lambda\setminus S_j}(\mu,B)}{Z(\mu,B)}\right)^{\delta_j/\beta}
\le e^{-|B|\sum_j|S_j|\delta_j}
=e^{-|B|\ell_\gamma}.
\label{eq:field-curve-factor}
\end{equation}
Thus the only change in $F(\gamma)$ is the replacement of the length factor $e^{-U\ell_\gamma/2}$ by $e^{-(U/2+|B|)\ell_\gamma}$. Replacing $U/2$ by $U/2+|B|$ in the decay rates $a_\pm$ therefore gives $\Delta=\sqrt{(U/2+|B|-W)^2-2W^2}$ whenever $U/2+|B|>(1+\sqrt2)W$. The chemical-potential factor is unchanged, so the plateau is again $|\mu-U/2|<\Delta$ and the sector bound is $E_0(V+q)-E_0(V)\ge\Delta|q|$ at $\mu=U/2$.

\subsubsection{Charge gap in the extended Hubbard model}
\label{app:extended-charge}

Here we consider the charge gap for the ``extended Hubbard model'' which corresponds to the Hubbard model supplemented by density-density interaction $v\sum_{\langle ij\rangle}(n_i-1)(n_j-1)$. We consider a graph with at most $z$ neighbors per site and for simplicity, set $B=0$. Since this interaction is diagonal in the occupation-number basis, the decomposition into doublon-holon curves still works. As before, consider a propagation interval of a given curve $\gamma$, and let $S$ denote the sites at which the curve has a doublon or a holon. The Hamiltonian governing the remaining sites $R=\Lambda\setminus S$ is now $H_R+D_S$, where $H_R$ is the extended Hubbard Hamiltonian on $R$ and $D_S$ consists of all density-density interaction terms involving at least one site in $S$, with the occupations on $S$ specified by $\gamma$. Since at most \(z|S|\) bonds touch \(S\) and
\(\|n_i-1\|_{\rm op}=1\), we have
\(\|D_S\|_{\rm op}\le z|v||S|\). Golden--Thompson inequality then gives $\Tr_R e^{-\beta(H_R+D_S)}
\le e^{\beta z|v||S|}Z_R$
and hence $\frac{\Tr_R e^{-\beta(H_R+D_S)}}{Z_\Lambda}
\le e^{\beta z|v||S|}\frac{Z_R}{Z_\Lambda}
\le e^{\beta z|v||S|}$. The last inequality follows as in the case \(v=0\) discussed earlier, since placing one electron on
each site of \(S\) makes all density-density interactions involving those
sites vanish. Using $\sum_j|S_j|\delta_j=\ell_\gamma$, the partition-function ratios in Eq.~\eqref{eq:app-normalized-curve} now give an additional factor $e^{z|v|\ell_\gamma}$. Thus, the entire calculation goes through with the replacement of $U/2$ by $U/2-z|v|$ in the length factor of $F(\gamma)$. We again obtain $E_0(V+q)-E_0(V)\ge\Delta|q|$ at $\mu=U/2$, where $\Delta=\sqrt{(U/2-z|v|-W)^2-2W^2}$, provided $U/2-z|v|>(1+\sqrt2)W$. The model is therefore at half filling for $|\mu-U/2|<\Delta$. Including a Zeeman field simply amounts to replacing \(U/2-z|v|\) by \(U/2+|B|-z|v|\) in the above bound and its condition of validity.

\subsection{The spin gap for the attractive Hubbard model}\label{app:attractive}

For the attractive Hubbard model, the roles of spin and charge are reversed compared with the repulsive case, and so are the roles of the chemical potential and magnetic field. Importantly, this correspondence in our
argument does \textit{not} rely on the graph being bipartite. We now follow the trajectories of singly occupied up-spin sites forward in imaginary time and those of singly occupied down-spin sites backward. The total winding of the curves now equals $M=N_\uparrow-N_\downarrow$, and we obtain the same winding identity as before, with $Q$ replaced by $M$.

To bound the partition-function ratios, we now place either an empty or a doubly occupied state on each site of $S$, whichever has lower energy. Since the energies of these two states are $\mu$ and $-U-\mu$, respectively, the energy expectation of each extended state is lowered by $\varepsilon_\mu|S|$, where $\varepsilon_\mu=-\min(\mu,-U-\mu)=U/2+|\mu+U/2|$. Thus, following the same argument as in the repulsive case, $Z_{\Lambda\setminus S}(\mu,B)/Z(\mu,B)\le e^{-\beta\varepsilon_\mu|S|}$.

The projected hopping norms are also the same as before. A singly occupied site can exchange with an empty or a doubly occupied site with hopping norm $|t_e|$. On the other hand, annihilating a pair of singly occupied sites with opposite spins gives a superposition of $\ket{d,0}$ and $\ket{0,d}$, each with an amplitude of magnitude $|t_e|$. The norm of this projected hop, as well as its adjoint, is therefore $\sqrt{2}|t_e|$.

Let $\ell_+$ and $\ell_-$ now denote the total durations of the up-spin and down-spin segments of $\gamma$, respectively. Combining the Zeeman factor $e^{B(\ell_+-\ell_-)}$ with the bound on the partition-function ratios gives $e^{-\varepsilon_\mu\ell_\gamma+\beta Bw_\gamma}$. Thus, the entire calculation for the repulsive model goes through with the replacements $U/2\to\varepsilon_\mu$ and $\mu-U/2\to B$. In particular, Eq.~\eqref{eq:app-sharp-thermal} now gives
\[
\frac{\langle|M|\rangle_{\mu,B}}{V}
\le\frac{1+(\varepsilon_\mu-W)/\Delta_\mu}
{e^{\beta(\Delta_\mu-|B|)}-1},
\]
where $\Delta_\mu=\sqrt{(\varepsilon_\mu-W)^2-2W^2}$, provided $\varepsilon_\mu>(1+\sqrt2)W$ and $|B|<\Delta_\mu$. Just as in the repulsive case, this implies a plateau, now with $M=0$ for $|B|<\Delta_\mu$, and hence the sector bound $E_\mu(M)-E_\mu(0)\ge\Delta_\mu|M|$.

\subsection{The single-particle Green's function}\label{app:green-function}

At zero temperature, Hastings and Koma~\cite{hastings_gap} proved
exponential spatial decay of equal-time fermion correlations for
short-range Hamiltonians with a nonzero many-body gap. Their argument
can be adapted to our single-particle Green's function even if the many-body
spectrum is gapless, since adding or removing one electron reaches
only sectors separated from the ground state by a charge gap for
repulsion or a spin gap for attraction. At nonzero temperature,
Hastings~\cite{HastingsFermi2004} proved exponential decay of equal-time
fermion correlations with a bound on the correlation length that grows
as $1/T$ at low temperature. In our strong-coupling regime we obtain
the stronger bound in Eq.~\eqref{eq:green-decay} below, which holds at
every imaginary-time separation with an explicit spatial decay rate
independent of temperature.

We proceed as in the calculation of $\langle|Q|\rangle_\mu$, except that the two electron insertions in $G_{ij,\sigma}(\tau)$ now give rise to an open doublon-holon curve. For the repulsive Hubbard model, adding an electron at $(j,0)$ either creates a doublon or fills a holon, so we follow the doublon forward in imaginary time or the holon backward. Since only the two electron insertions have a single incident doublon or holon segment, each contributing history contains exactly one open curve $\gamma$ connecting $(j,0)$ to $(i,\tau)$, in addition to any closed curves. We again group the hopping histories according to $\gamma$. Let $O_0=c^\dagger_{j\sigma}$ and let $O_1,\ldots,O_{r_\gamma+1}$ denote, in chronological order, the $r_\gamma$ hops on $\gamma$ and the insertion $c_{i\sigma}$ at time $\tau$. As before, in the interval of duration $\delta_m$ following $O_m$, the curve fixes the occupations on a set $S_m$ with projector $P_m$. Summing over the hops not belonging to $\gamma$ gives $A_m=P_m e^{-\delta_m H_{\Lambda\setminus S_m}}$. Thus,
\begin{equation}
ZG_{ij,\sigma}(\tau)=
\int_{\gamma:(j,0)\to(i,\tau)}\!\mathcal D\gamma\,
e^{-(U-\mu)\ell_+-\mu\ell_-}
\Tr\!\left[(A_{r_\gamma+1}O_{r_\gamma+1})\cdots(A_0 O_0)\right].
\label{eq:green-open-path}
\end{equation}

The two projected electron operators have norm at most one. Applying trace H\"older to Eq.~\eqref{eq:green-open-path} as in Eq.~\eqref{eq:app-normalized-curve} gives the same product of partition-function ratios. By Eq.~\eqref{eq:field-curve-factor} this supplies a factor $e^{-|B|\ell_\gamma}$. Thus,
\begin{equation}
|G_{ij,\sigma}(\tau)|\le
\int_{\gamma:(j,0)\to(i,\tau)}\!\mathcal D\gamma\,
e^{-(U/2+|B|)\ell_\gamma+(\mu-U/2)(\ell_+-\ell_-)}
(\sqrt{2})^{\#(d\leftrightarrow h)}
\prod_{\text{hops }e\text{ on }\gamma}|t_e| .
\label{eq:green-path-bound}
\end{equation}
To show the exponential decay of $|G_{ij,\sigma}(\tau)|$, we would now like to extract a factor $e^{-\kappa d(i,j)}$ from
the bound in Eq.~\eqref{eq:green-path-bound}, with a prefactor
independent of the graph distance $d(i,j)$, for as large a value
of $\kappa>0$ as possible. Such a bound would give a correlation
length at most $1/\kappa$. Since any curve connecting $j$ to $i$
has at least $d(i,j)$ hops, we have
$1\le e^{-\kappa d(i,j)}e^{\kappa r_\gamma}$. Thus the integral
in Eq.~\eqref{eq:green-path-bound} is bounded by
$e^{-\kappa d(i,j)}$ times the same integral with each hopping
factor $|t_e|$ replaced by $e^\kappa|t_e|$.
For fixed directions of propagation and durations, we bound the
sum over the allowed sequences of sites by allowing all sequences
of $r$ hops from $j$ to $i$. This gives
$e^{\kappa r}(K^r)_{ji}\le(e^\kappa W)^r$, where
$K_{ij}=|t_{ij}|$.
We are therefore left to bound the sum over directions and the
integrals over durations with $W$ replaced by $e^\kappa W$.
The requirement that this bound remain finite will determine
the allowed values of $\kappa$.

The change of variables from the $r$ hopping times to the first $r$ propagation durations again has unit absolute Jacobian, with the final duration fixed by the constraint $s=\sum_{m=0}^r\eta_m s_m=\tau+k\beta$, where $\eta_m=\pm1$ denotes the direction of propagation and $k$ is an integer. At fixed net displacement $s$, the chemical-potential factor $e^{(\mu-U/2)s}$ can be taken outside the integral. Relaxing the self-avoidance constraint while retaining the constraint on $s$, we are back to the walk problem considered in Appendix~\ref{app:telegraph-thermal-bound}, now with a factor $e^\kappa W$ for each hop, an additional factor of $\sqrt2$ for each reversal, and a factor $e^{-(U/2+|B|)L}$ for a walk of total length $L$.
At the two endpoints, the electron insertions can connect either to a
doublon segment or to a holon segment. Thus, unlike for the closed winding curves encountered in the calculation of
\(\langle |Q| \rangle\), the open curve may start and end in either direction of propagation, and the walk weight $R_\kappa(s)$ at net displacement $s$ is obtained by summing over both the initial and final directions in the telegraph process.

Using the same transfer matrix \(M(p)\) as before, but with hopping
weight \(e^\kappa W\) and \(a_\pm=U/2+|B|\mp p\), we obtain, for \(|p|<\Delta(\kappa)\), \(\int_{\mathbb R}\dd s\,e^{ps}R_\kappa(s)
=\sum_{\eta,\eta'=\pm1}[(I-M(p))^{-1}]_{\eta\eta'}/a_{\eta'}
=2[U/2+|B|+(\sqrt2-1)e^\kappa W]/[\Delta(\kappa)^2-p^2]\),
where
\(\Delta(\kappa)=\sqrt{(U/2+|B|-e^\kappa W)^2
	-2e^{2\kappa}W^2}\).
For \(U/2+|B|>(1+\sqrt2)e^\kappa W\), inverting the transform gives
\(R_\kappa(s)=C_\kappa e^{-\Delta(\kappa)|s|}\), where
\(C_\kappa=[U/2+|B|+(\sqrt2-1)e^\kappa W]/\Delta(\kappa)\).

For the Green's function, the endpoints are separated by \(\tau\) on the
thermal circle, so on the unwrapped imaginary-time axis the open curve can
have net displacement
\(s=\tau+k\beta\) for any \(k\in\mathbb Z\). We must therefore sum over
these possible windings. Writing
\(\Delta_\pm=\Delta(\kappa)\mp(\mu-U/2)\), we obtain
\begin{align}
|G_{ij,\sigma}(\tau)|
&\le C_\kappa e^{-\kappa d(i,j)}
\sum_{k\in\mathbb Z}
e^{-\Delta(\kappa)|\tau+k\beta|
	+(\mu-U/2)(\tau+k\beta)}
\nonumber\\
&= C_\kappa e^{-\kappa d(i,j)}
\left(\frac{e^{-\Delta_+\tau}}{1-e^{-\beta\Delta_+}}
+\frac{e^{-\Delta_-(\beta-\tau)}}{1-e^{-\beta\Delta_-}}\right).
\label{eq:green-decay}
\end{align}
The two terms come from \(k\geq0\) and \(k<0\), respectively.
The sum converges provided
\(\Delta(\kappa)>|\mu-U/2|\). Thus we may choose any
\(0<\kappa<\kappa_*\), where $\kappa_*=
\log\!\left[
\frac{\sqrt{2(U/2+|B|)^2-(\mu-U/2)^2}-(U/2+|B|)}{W}
\right]$. The condition for a nonzero charge gap,
\(|\mu-U/2|<\Delta(0)\), guarantees \(\kappa_*>0\). At \(\mu=U/2\), this simplifies to \(\kappa_*=\log[(U/2+|B|)/((1+\sqrt2)W)]\).
The optimal spatial decay length obtained
from this bound is therefore $1/\kappa_*$. Taking $\beta\to\infty$ at fixed spatial separation, Eq.~\eqref{eq:green-decay}
also gives exponential decay in imaginary time,
$|G_{ij,\sigma}(\tau)|\le C_\kappa e^{-\kappa d(i,j)}e^{-\Delta_+\tau}$. At $B = 0$ and $\mu = U/2$, deep in the large-$U$ regime, the bound indicates a correlation length \(\xi\sim1/\log(U/W)\) and a correlation time  \( \sim 1/U\). This makes sense physically. Deep in the Mott regime, each hop has amplitude of order \(W\), while propagation of the doublons/holons costs an energy of order \(U\) leading to unequal-space Green's function decaying as $(W/U)^{d(i,j)}$. The temporal decay scale for the unequal-time Green's function on the other hand is related to the inverse of the energy gap $\sim U$.

For the attractive Hubbard model, adding an electron of spin $\sigma$ either creates a singly occupied site of spin $\sigma$ or converts a site occupied by the opposite spin into a doublon. The path from $j$ to $i$ thus follows spin $\sigma$ forward in time and the opposite spin backward. As in Appendix~\ref{app:attractive}, the partition-function ratios are bounded by $e^{-\varepsilon_\mu\ell_\gamma}$. The Zeeman factor is $e^{B(\tau+k\beta)}$ for spin up and $e^{-B(\tau+k\beta)}$ for spin down. Thus we obtain Eq.~\eqref{eq:green-decay} with $U/2+|B|$ replaced by $\varepsilon_\mu$ in $\Delta(\kappa)$ and $C_\kappa$, and $\mu-U/2$ replaced by $B$ for spin up or $-B$ for spin down in $\Delta_\pm$. When $\varepsilon_\mu>(1+\sqrt2)W$, for each field $B$ with $|B|<\Delta_\mu$ we can likewise choose $\kappa>0$ small enough that $\Delta(\kappa)>|B|$.

\section{Sensitivity to boundary conditions}
\label{app:spatial}

In this appendix we show that changing the boundary condition from periodic to antiperiodic changes the ground-state energy of the half-filled repulsive Hubbard model by an amount exponentially small in the circumference of the torus. For definiteness, we consider nearest-neighbor hopping on a square lattice of size $L_x\times L_y$ with periodic boundary conditions and lattice spacing set to one. For simplicity, we take $B=0$ and $\mu=U/2$. Inserting a flux $\phi$ along the $x$ direction amounts to replacing $t_{i,i+\hat{x}}$ by $t_{i,i+\hat{x}}e^{-i\phi/L_x}$, while leaving all other hopping amplitudes unchanged. Since the magnitudes of the hopping amplitudes are unchanged, our charge-gap bound guarantees that the grand-canonical ground state remains at half filling for every $\phi$ when $U/2>(1+\sqrt2)W$, which we assume throughout. Writing $Z(\phi)=\Tr e^{-\beta H(\phi)}$, the change in the ground-state energy is
\begin{equation}
E(\phi)-E(0)=-\lim_{\beta\to\infty}\frac1\beta
\log\frac{Z(\phi)}{Z(0)}
=-\lim_{\beta\to\infty}\frac1\beta\int_0^\phi\dd\phi'\,
\partial_{\phi'}\log Z(\phi').
\label{eq:app-flux-derivative}
\end{equation}

As in the main text, we write the partition function as a sum over many-electron hopping histories, $Z(\phi)=\sum_X a_\phi(X)$. The flux multiplies the amplitude of each electron hop along the positive (negative) $x$ direction by $e^{i\phi/L_x}$ ($e^{-i\phi/L_x}$). Recall from Fig.~\ref{fig:curves}(a) that each horizontal segment of an oriented doublon-holon curve points in the direction of the corresponding electron hop. Thus, denoting the signed spatial winding number of a curve $\gamma$ along the $x$ direction by $w_x(\gamma)$, we have $a_\phi(X)=a_0(X)\exp[i\phi\sum_{\gamma\subset X}w_x(\gamma)]$. We can now proceed just as in the derivation of Eq.~\eqref{eq:curve-trace}:
\begin{align}
\partial_\phi\log Z(\phi)
&=\frac{i}{Z(\phi)}\sum_X a_\phi(X)
\sum_{\gamma\subset X}w_x(\gamma)
\nonumber\\
&=\frac{i}{Z(\phi)}\int\mathcal D\gamma\,w_x(\gamma)
\sum_{X\supset\gamma}a_\phi(X)
\nonumber\\
&=\frac{i}{Z(\phi)}\int\mathcal D\gamma\,w_x(\gamma)e^{-U\ell_\gamma/2}
\Tr[A_{r_\gamma}T_{e_{r_\gamma}}A_{r_\gamma-1}
\cdots T_{e_1}A_0].
\label{eq:app-flux-curve}
\end{align}
Here the last equality follows from precisely the same regrouping of histories as in Eq.~\eqref{eq:curve-trace}, except that there is no factor of $\operatorname{sgn}(Q)$ in the trace. All the hopping operators and complementary Hamiltonians entering $A_j$ are evaluated at flux $\phi$. The differentiation and regrouping are justified by the same absolute convergence argument as before, since a history with $n$ hops satisfies $\sum_{\gamma\subset X}|w_x(\gamma)|\le n/L_x$. Note that the integral in Eq.~\eqref{eq:app-flux-curve} includes all closed curves, including those that do not cross $\tau=0$.

We now bound the contribution of the spatially winding curves. Since the flux leaves the projected hopping norms unchanged, and the partition-function comparison $Z_{\Lambda\setminus S}(\phi)\le Z_\Lambda(\phi)$ still holds, applying the trace H\"older inequality as before gives the same positive weight $F(\gamma)$ as in Eq.~\eqref{eq:elementary-start}. Since each hop advances at most one column, a curve with $r$ hops satisfies $L_x|w_x(\gamma)|\le r$. Thus only curves with at least $L_x$ hops contribute, and
\begin{equation}
|\partial_\phi\log Z(\phi)|
\le \int\mathcal D\gamma\,|w_x(\gamma)|F(\gamma)
\le \frac1{L_x}\sum_{r\ge L_x}
r\int_{r_\gamma=r}\mathcal D\gamma\,F(\gamma).
\label{eq:spatial-hop-sum}
\end{equation}
Here the factor $r$ counts the choices of a starting hop on the curve. Starting at site $i$, we bound the spatial sum by allowing all $r$-hop walks back to $i$, whose hopping weights sum to $(K^r)_{ii}$. Integrating the time of the starting hop gives $\beta$. There are two choices for its outgoing time direction, and its hopping factor, apart from $|t_e|$, is at most $\sqrt2$. At each of the remaining $r-1$ hops, summing over the two outgoing directions gives a factor $1+\sqrt2$, while the preceding propagation duration integrates to at most $\int_0^\infty e^{-Us/2}\dd s=2/U$. As before, the change of variables from hopping times to propagation durations has unit absolute Jacobian. The final duration is uniquely fixed by closure on the time circle, since nonoverlap requires it to lie in $(0,\beta]$, and its propagation factor is at most one. Thus,
\begin{equation}
r\int_{r_\gamma=r}\mathcal D\gamma\,F(\gamma)
\le 2\sqrt2\,\beta
\left[\frac{2(1+\sqrt2)}{U}\right]^{r-1}
\Tr K^r
\le 2\sqrt2\,\beta VW\,\zeta^{r-1},
\label{eq:spatial-fixed-hop-bound}
\end{equation}
where $\zeta=2(1+\sqrt2)W/U<1$. Thus every additional hop contributes a factor $\zeta<1$, while a spatially winding curve requires at least $L_x$ hops. Since this bound is independent of $\phi$, substituting it into Eq.~\eqref{eq:spatial-hop-sum} and then Eq.~\eqref{eq:app-flux-derivative} gives
\begin{equation}
|E(\phi)-E(0)|
\le \frac{2\sqrt2\,|\phi|VW}{L_x}
\sum_{r\ge L_x}\zeta^{r-1}
=\frac{2\sqrt2\,|\phi|VW}{L_x}
\frac{\zeta^{L_x-1}}{1-\zeta}.
\label{eq:spatial-energy-bound}
\end{equation}
The argument applies equally to $d$-dimensional tori, where at fixed aspect ratio $V/L_x$ grows only as $L_x^{d-1}$. In particular, changing from periodic ($\phi=0$) to antiperiodic ($\phi=\pi$) boundary conditions changes the ground-state energy by at most $C A_\perp e^{-cL_x}$, where $A_\perp=V/L_x$ and $C,c>0$ are independent of the system size.

For attraction at fixed $\mu$ and $B=0$, we twist the two spin species in opposite directions, replacing $t_{i,i+\hat{x}}$ by $t_{i,i+\hat{x}}e^{-i\phi/L_x}$ for spin up and by $t_{i,i+\hat{x}}e^{i\phi/L_x}$ for spin down. Recall that we now follow the singly occupied up-spin sites forward and the singly occupied down-spin sites backward in imaginary time. Consequently, the horizontal segments of the oriented curves point in the direction of the electron hop for spin up and opposite to it for spin down. Thus the same relation between the flux-dependent amplitude and the spatial winding numbers holds. As in Appendix~\ref{app:attractive}, the bound on the weight of each curve is obtained from that for repulsion by replacing $U/2$ by $\varepsilon_\mu$. We therefore obtain Eq.~\eqref{eq:spatial-energy-bound} with $\zeta=(1+\sqrt2)W/\varepsilon_\mu<1$, provided $\varepsilon_\mu>(1+\sqrt2)W$. Note that at $\phi=\pi$ both spin species have antiperiodic boundary conditions.

 For local fermion systems with a spin gap and a unique ground state, Ref.~\cite{HastingsFlux2007} constructed a trial state at $\pi$ flux whose energy is exponentially close to the zero-flux ground-state energy. Our direct winding argument bounds the change in ground-state energy for every charge
twist in the half-filled repulsive model, without assuming
a spin gap or a unique ground state. Although we considered nearest-neighbor hopping, the results remain qualitatively unchanged for any finite-range hopping, since a spatially winding curve must still contain a number of hops proportional to $L_x$.

\end{onecolumngrid}

\end{document}